\documentclass[aps,prb,reprint,superscriptaddress]{revtex4-2}

\usepackage{graphicx}
\usepackage{amsmath,amssymb}
\usepackage{dcolumn}% Align table columns on decimal point
\usepackage{bm}% bold math
\usepackage{braket}
\usepackage[colorlinks=true, allcolors=blue]{hyperref}
\usepackage{cleveref}
\usepackage{xcolor}
\usepackage{placeins}
\newcommand{\vse}{V_{\mathrm{Se}}}
\newcommand{\vn}{V_{\mathrm{N}}}
\newcommand{\sbse}{Sb$_2$Se$_3$}

\begin{document}

\title{Electronic origins of Brillouin-zone sampling effects on potential-energy surfaces of defects in solids}

% TODO: fill in authors and affiliations
\author{Shanshan Wang}
\affiliation{Department of Physics, Shanghai Normal University, Shanghai, China}
\affiliation{College of Integrated Circuits and Micro-Nano Electronics and Key Laboratory of Computational Physical Sciences (MOE), Fudan University, Shanghai, China}
\author{Junjie Zhou}
\affiliation{College of Integrated Circuits and Micro-Nano Electronics and Key Laboratory of Computational Physical Sciences (MOE), Fudan University, Shanghai, China}
\author{Menglin Huang}
\email{menglinhuang@fudan.edu.cn}
\affiliation{College of Integrated Circuits and Micro-Nano Electronics and Key Laboratory of Computational Physical Sciences (MOE), Fudan University, Shanghai, China}
\author{Shiyou Chen}
\email{chensy@fudan.edu.cn}
\affiliation{College of Integrated Circuits and Micro-Nano Electronics and Key Laboratory of Computational Physical Sciences (MOE), Fudan University, Shanghai, China}

\date{\today}

\begin{abstract}
First-principles calculations of defect dynamics in solids rely on accurate potential-energy surfaces (PESs) of defects away from equilibrium. Lattice displacements can change the relative energies of localized defect states and extended conduction-band (CB) states, making the electronic structure and PES sensitive to Brillouin-zone (BZ) sampling. Here, using a $k$-resolved two-state Hamiltonian, we identify two mechanisms underlying this sampling sensitivity. First, in the presence of finite coupling between the defect and CB states, lattice displacements that bring the defect level closer to the CB reduce the localization of the defect state and cause it to inherit the CB dispersion. This leads to substantial differences in the calculated PES even when the electronic occupations remain unchanged. In this regime, the widely used $\Gamma$-only sampling in regular defect calculations  underestimates the gradient of the PES. We demonstrate this mechanism for electron capture at the selenium vacancy in Sb$_2$Se$_3$, where the underestimation of the PES by $\Gamma$-only sampling removes the intersection of the two PESs in the configuration-coordinate diagram, yielding a capture coefficient 3-4 orders of magnitude lower than that obtained using an off-center $k$-point. Second, in the weak-coupling regime, the defect level crosses the CB at different lattice configurations at different $k$ points. Different BZ samplings can thus lead to different electronic occupations despite the same nominal supercell charge. For the neutral nitrogen vacancy in GaN, we show that such occupation changes are accompanied by pronounced differences in the local lattice dynamics obtained from ab initio molecular dynamics simulations. Our results demonstrate that a proper choice of $k$-points for BZ sampling in defect PES calculations requires an understanding of how the localization and occupation of defect states evolve with lattice displacement.
\end{abstract}

\maketitle

\section{Introduction}

Accurate evaluations of nonradiative carrier capture, defect
migration, and finite-temperature defect dynamics depend on
potential-energy surfaces (PESs) away from equilibrium
\cite{Alkauskas2016JAP,Estreicher2000PSSB,Alkauskas2014PRB,Kyrtsos2016PRB,Estreicher2001PhysicaB}.
In first-principles supercell calculations, a configuration-coordinate
(CC) diagram samples total energies along a path between relaxed
geometries \cite{Alkauskas2014PRB}, molecular dynamics (MD) evaluates
forces at thermally displaced configurations \cite{Car1985PRL},
and a nudged-elastic-band calculation samples the PES along a
reaction path \cite{Henkelman2000JCP}. These methods require
accurate total energies and, where applicable, forces at displaced
geometries. For a PES assigned to a particular defect charge
state, the calculation must follow consistently the charge as the atoms move.

Displacements can shift a localized defect level through changes in
orbital overlap, local symmetry, and crystal fields
\cite{Kim2019PRB,Lee2026PRM,Zhang2001PRB,Janotti2007PRB,Wang2021AVDP,Baraff1980PRB,stoneham2001theory}.
When a donor level approaches the conduction band, the electron can
be shared between the defect and the host. In the limiting
configurations of Fig.~\ref{fig1}(a,b), it is bound to the defect
($A^0$) or in a conduction-band state
[$A^++e^-(\mathrm{CB})$]. Both configurations have the same total
supercell electron number $N_e$. The separation between the defect-state energy and CB-state energy
depends on the sampling $k$-points because CB is dispersive
\cite{Lany2005PRB}. A choice of $k$-points can therefore affect the electronic occupation and thus the total energies.

The influence of $k$-point sampling on defect electronic structure has been well-established at equilibrium \cite{Shim2005PRB,Schultz2016PRB}.
For donor levels above the conduction-band minimum (CBM), off-center
$k$-points can preserve the localized occupation used to compute
charge transition levels
\cite{Janotti2012PSSa,Kumagai2017PRAppl}.
Special-$k$-point sampling can also cancel leading contributions to the
dispersion from interactions between periodic images
\cite{Baldereschi1973PRB,Chadi1973PRB,Makov1996PRB,Probert2003PRB}.
Meanwhile, $\Gamma$-inclusive meshes are also widely used, particularly for band
edges at the zone center. However, all these discussions are based on the static picture, where defect stays at its equilibrium configuration. At displaced configurations, a defect level that is originally
inside the gap and correctly occupied at equilibrium can approach the band edge. $k$-point sampling tests at equilibrium can therefore miss changes in both localization and occupation
along a PES.

To show possible influences of Brillouin-zone (BZ) sampling on the calculated PES, we firstly introduce a two-state Hamiltonian model, which identifies two regimes where improper samplings can introduce errors in the PES. Two realistic examples provided by first-principles calculations are then used to confirm our theoretical analyses. The results reveal that the calculated PES of defect may be incorrect even with regular first-principles calculations.

\section{Methods}

\subsection{First-principles calculations}

Our first-principles calculations are based on density functional
theory (DFT), as implemented in the Vienna ab initio
simulation package (VASP) \cite{VASP}. Structural relaxations and
total-energy calculations were performed within the framework of the
projector augmented-wave (PAW) method \cite{PAW}. For \sbse{}, a 240-atom supercell was used. The formation energies,
PESs, and capture coefficients were calculated with
the hybrid functional of Heyd, Scuseria, and Ernzerhof (HSE) \cite{HSE} with a
mixing parameter of 0.16 and a plane-wave cutoff energy of
350~eV, without spin polarization and with Gaussian smearing of 0.05~eV.
Besides $\Gamma$-only sampling and the single special point
$(1/4,1/4,1/4)$, the $\vse^{0}$ PES was also calculated with a
$\Gamma$-centered (G222) and a Monkhorst--Pack (M222) $2\times2\times2$ mesh. For GaN, the molecular dynamics calculations employed the
generalized gradient approximation parametrized by Perdew, Burke, and
Ernzerhof (GGA-PBE) \cite{PBE}, with a plane-wave cutoff energy of 400~eV and a
supercell containing 96 lattice sites (95 atoms with the vacancy), with Ga $4s^24p^1$
electrons treated as valence. The lattice constants were fixed at the experimental value $a=3.18$~\AA{} and
$c=5.17$~\AA{}, and the atomic positions
were relaxed with PBE. The $\Gamma$-only trajectory used a fixed spin moment of
1~$\mu_B$ to prevent spin collapse.
In all structural relaxations and
total-energy calculations, the force convergence criterion was set to
0.01~eV/\AA{} and the total-energy convergence criterion to
$10^{-5}$~eV.

The localized character of a Kohn--Sham state was quantified
from the site-projected weights as $w_{\mathrm{loc}}$, the fraction
of its weight on the atoms surrounding the defect. For $\vse$
in \sbse{}, these are the nine Sb and Se atoms that each carry
at least 2\% of the defect-state weight at $Q=0$; for $\vn$ in
GaN, they are the four Ga atoms adjacent to the vacancy.

\subsection{Configuration coordinate and electron capture}

We describe the structural path between the relaxed $\vse^{+1}$
and $\vse^{0}$ geometries by a single effective mass-weighted
coordinate \cite{Alkauskas2014PRB}. The displacement between the
two minima has length
\begin{equation}
\label{eq:Q}
\Delta Q^2 = \sum_{\alpha,i} m_{\alpha} \Delta R_{\alpha,i}^2
\end{equation}
where $m_\alpha$ is the atomic mass of atom $\alpha$, and $\Delta R_{\alpha,i}$ is the
displacement between the relaxed equilibrium configurations of the
initial and final charge states. The minimum of the final state is placed at $Q = 0$, and that of the
initial state at $Q = \Delta Q$. The CC diagram is constructed by
calculating the total energies of the two states as functions of $Q$.

We use Fermi's golden rule in the static-coupling approximation \cite{Alkauskas2014PRB},
\begin{equation}\label{rate}
    C=fV\frac{2\pi}{\hbar}\sum_{m,n} \rho_m \left | W_{if} \left < \chi_m|Q|\chi_n \right > \right |^2 \delta (\Delta E + E_m - E_n),
\end{equation}
Here, $f$ is the Sommerfeld factor, which describes the Coulomb
interaction between the captured electron and the positively charged
defect center. $V$ is the supercell volume, and $\rho_m$ is the
thermal occupation of the initial state.
$W_{if} = \langle \psi_i | \partial H / \partial Q | \psi_f \rangle$
is the electronic coupling term along the configuration coordinate. Within first-order perturbation theory it can be expressed as
$W_{if} = (\epsilon_f-\epsilon_i)\langle \psi_i | \partial \psi_f / \partial Q \rangle$, 
and in practice is evaluated by finite differences over a set of
displaced configurations along $Q$.
$\langle \chi_m | Q | \chi_n \rangle$ is the Herzberg--Teller-type
vibrational coupling \cite{Zhou2025PRB}, which in the 1D approximation can be
obtained analytically (or by numerical integration) from the
displaced harmonic-oscillator wave functions corresponding to the two
parabolas in the CC diagram. The $\delta$ function ensures energy
conservation, and $\Delta E$ is the electronic transition energy for
the capture of an electron from the CBM into the $(0/+1)$ transition
level. The transition level is calculated by the standard supercell
method \cite{Freysoldt2014RMP,ZSB1998PRB,csy2010PRB}, and the FNV finite-size correction is applied \cite{FNV2009PRL}.

\subsection{Molecular dynamics trajectory simulations and
atomic-displacement ACF and FFT analysis}

The finite-temperature lattice dynamics of the neutral nitrogen
vacancy ($\vn^{0}$) in wurtzite GaN was studied by DFT-based
Born--Oppenheimer ab initio molecular dynamics (AIMD) \cite{Car1985PRL, Kresse1993PRB}. The ionic
equations of motion were integrated in the canonical (NVT) ensemble
using the velocity Verlet algorithm with a time step of 1~fs, the
temperature was maintained at 300~K by a Nos\'e--Hoover thermostat \cite{nose1984unified,Hoover1985PRA},
and the atomic configuration was recorded at every step. To
adequately sample the local vibrations of the defect and suppress
statistical noise, each trajectory accumulates about 20~ps. One
trajectory was calculated at $\Gamma$ and the other at the
special $k$ point $(1/4,1/4,1/4)$
\cite{Monkhorst1976PRB,Probert2003PRB}. The supercell, functional,
cutoff energy, number of valence electrons, thermostat, and time
step were common to both calculations. For the spin treatment,
see the first-principles setup above.

\begin{figure*}[t]
\centering
\includegraphics[width=\textwidth]{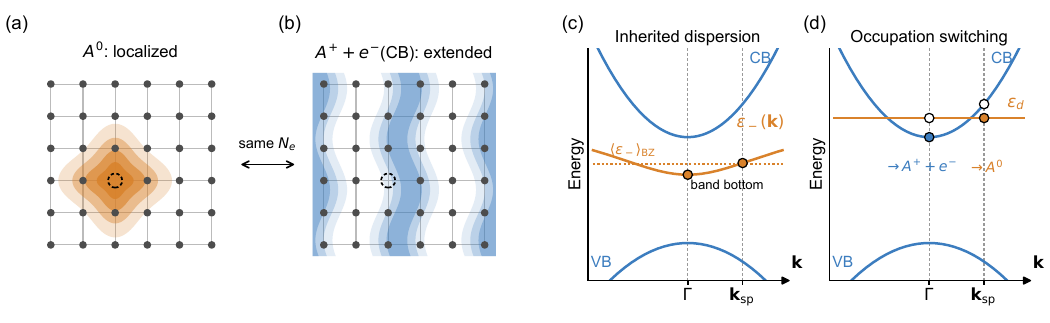}
\caption{
Electronic configurations at fixed supercell electron number $N_e$
and their dependence on $k$-point sampling.
(a) Localized configuration $A^0$ and (b) extended configuration
$A^++e^-(\mathrm{CB})$ at the same vacancy (dashed circle).
(c) Hybridization gives the occupied defect state (orange)
a dispersion. $\Gamma$ samples the minimum, while the dotted
line marks the Brillouin-zone average.
(d) Occupation switching in the weak-coupling limit. The conduction
state lies below the localized level $\varepsilon_d$ at $\Gamma$
and above it at the special point $\mathbf{k}_{\mathrm{sp}}$.
Filled and open circles denote occupied and empty states.
}
\label{fig1}
\end{figure*}

To characterize how the local defect environment deviates from
equilibrium over time, we denote the Cartesian coordinate of atom $i$
at time $t$ as $R_i(t)$. The time-averaged position along the
trajectory is then
\begin{equation}
\label{eq:Ravg}
\langle R_i \rangle = \frac{\sum_{t} R_i(t)}{N_t},
\end{equation}
where $N_t$ is the number of recorded frames. We use
fluctuations about this time-averaged position to measure the local
vibrations. The instantaneous displacement fluctuation is
\begin{equation}
\label{eq:ut}
u_i(t) = R_i(t) - \langle R_i \rangle .
\end{equation}
Centering the trajectory removes the static offset. Its
autocorrelation function (ACF) measures how long displacements
remain correlated \cite{ACF1969PR,allen2017computer}.
\begin{equation}
\label{eq:ACF}
C_i(\tau) = \langle u_i(t)\, u_i(t + \tau) \rangle ,
\end{equation}
where $\tau$ is the time delay. For the atoms in a region $\Omega$, we average the
individual displacement ACFs.
\begin{equation}
\label{eq:ACFregion}
C_{i \in \Omega}(\tau)
  = \frac{\sum_{i \in \Omega} C_i(\tau)}{N_\Omega}
  = \frac{\sum_{i \in \Omega}
      \langle u_i(t)\, u_i(t + \tau) \rangle}{N_\Omega},
\end{equation}
where $N_\Omega$ denotes the number of atoms in region $\Omega$. When
$\tau$ equals 0, the displacement ACF reduces to the atomic
mean-square displacement, which reflects the variance of the atomic
displacement fluctuations. For a single atom, it reads
\begin{equation}
\label{eq:MSD}
C_i(0) = \left\langle u_i(t)^2 \right\rangle .
\end{equation}
Similarly, for the atoms within region $\Omega$,
$C_{i \in \Omega}(0) = \sum_{i \in \Omega} C_i(0) / N_\Omega$, which
measures the strength of the atomic thermal fluctuations.

The lattice vibrations to which the defect coordinates couple are
identified from the spectral function of the displacement
fluctuations, obtained as the Fourier transform of the displacement
ACF. For the atoms within region $\Omega$,
\begin{equation}
\label{eq:spectral}
S_{i \in \Omega}(\omega)
  = \int C_{i \in \Omega}(\tau)\, e^{-i \omega \tau}\, d\tau .
\end{equation}
The spectral functions are broadened with a Gaussian kernel of
standard deviation $\sigma = 0.1$~THz to suppress the spectral noise
arising from the finite trajectory length. The positions of the
spectral peaks identify the dominant local vibrational frequencies in
which the defect atoms participate.

\section{Results and discussion}

\subsection{A \texorpdfstring{$k$}{k}-resolved two-state Hamiltonian}
\label{sec:tracking_model}

We start with the two orbitals displayed in Fig.~\ref{fig1}(a,b), i.e., 
an orbital localized at the defect, $|d\rangle$, and an
extended CB orbital, $|c_{\mathbf{k}}\rangle$. Similar models describing the hybridization between localized impurity states and extended host-band states have been widely used in studies of semiconductor impurities \cite{Shan1999PRL,Wal2000PRL}.
At each $\mathbf{k}$-point, we take them to be orthogonal.
At mass-weighted configuration $Q$, this two-state Hamiltonian is,
\begin{equation}
H_{\mathbf{k}}(Q)=
\begin{pmatrix}
\varepsilon_d(Q) & V_{\mathbf{k}}\\
V_{\mathbf{k}}^* & \varepsilon_c(\mathbf{k},Q)
\end{pmatrix},
\label{eq:two_state_model}
\end{equation}
where the diagonal elements are the isolated orbital energies. The energy of defect orbital $\varepsilon_d$ is
taken to be flat in $\mathbf{k}$, while CB energy $\varepsilon_c$ varies. The off-diagonal element
$V_{\mathbf{k}}$ is the coupling strength between two orbitals and is taken to be independent
of $Q$.

\begin{samepage}
The energy difference between two orbitals is
\begin{equation}
\delta_{\mathbf{k}}(Q)=\varepsilon_c(\mathbf{k},Q)-\varepsilon_d(Q).
\label{eq:level_separation}
\end{equation}
Thus $\delta_{\mathbf{k}}>0$ means that the defect orbital lies
below the CB.
\end{samepage}
Diagonalizing Eq.~(\ref{eq:two_state_model}) gives two energies,
\begin{equation}
\varepsilon_{\pm}(\mathbf{k},Q)=
\frac{\varepsilon_d+\varepsilon_c}{2}
\pm\frac{1}{2}\sqrt{\delta_{\mathbf{k}}^2+4|V_{\mathbf{k}}|^2}.
\label{eq:two_state_eigenvalues}
\end{equation}
For the lower-energy state $|\psi_-\rangle$, the fraction of its
wavefunction weight on the localized defect orbital is
\begin{equation}
n_d(\mathbf{k},Q)=|\langle d|\psi_-\rangle|^2
=\frac{1}{2}\left(1+\frac{\delta_{\mathbf{k}}}
{\sqrt{\delta_{\mathbf{k}}^2+4|V_{\mathbf{k}}|^2}}\right).
\label{eq:defect_weight}
\end{equation}
Correspondingly, $1-n_d$ is the weight on the extended CB orbital.
These weights show where the electron is when it occupies the lower-energy state
$|\psi_-\rangle$.

\begin{figure*}[t]
\centering
\includegraphics[width=0.9\textwidth]{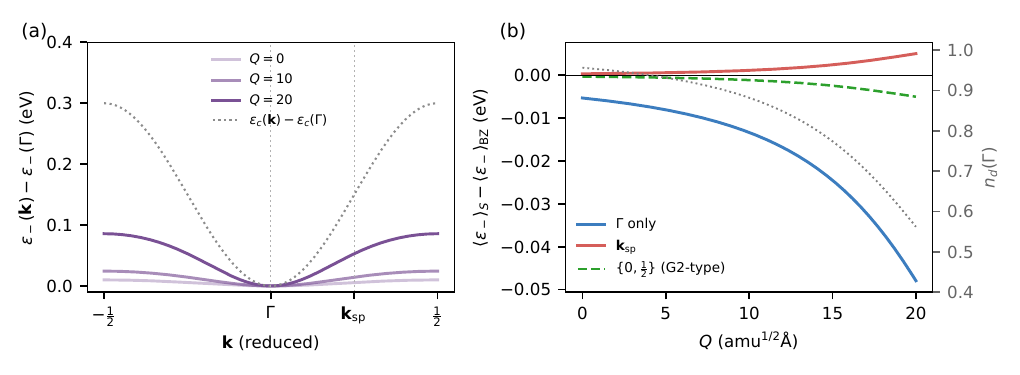}
\caption{
Inherited dispersion and sampling error in the two-state model.
The one-dimensional band is $\varepsilon_c(k)=W[1-\cos(2\pi k)]/2$
with $W=0.30$~eV, $|V|=0.20$~eV, and
$\varepsilon_d(Q)=-0.90+0.0425Q$~eV, with $Q$ in
amu$^{1/2}$\AA.
(a) Energy of the lower state relative to its value at $\Gamma$
for three displacements. The dotted curve is the unhybridized
conduction-band dispersion.
(b) Energy relative to the full BZ average, $\Delta_S$, for
$\Gamma$ alone, $k_{\mathrm{sp}}=1/4$,
and the equal-weight average at $k=0$ and $1/2$. The dotted line
shows $n_d(\Gamma)$ on the right axis.
}
\label{fig:model_hybridization}
\end{figure*}

Now we follow the defect level as $Q$ changes. For finite coupling strength, if defect level approaches
CB from below and their energy difference $\delta_{\mathbf{k}}(Q)$ becomes
comparable to $2|V_{\mathbf{k}}|$, the occupied state gradually
gains CB orbital character \cite{Persson2005PRB}. This is schematically plotted
in Fig.~\ref{fig1}(c), where the resulting lower-energy state stays occupied at
two sampling $k$-points and has different energies at those points.
Section~\ref{sec:hybridization} illustrates how that displacement-induced dispersion affects the PES.

In the weak-coupling limit where $|V_{\mathbf{k}}| \ll |\delta_{\mathbf{k}}(Q)|$,
the fraction in Eq.~(\ref{eq:defect_weight}) is close to $+1$
or $-1$. As long as the defect level stays below CB, $n_d$ stays close to 1. If it moves above CB, $n_d$ drops to nearly 0 over a narrow range around
the crossing \cite{Lany2005PRB}. In Fig.~\ref{fig1}(d) this has already happened at
$\Gamma$, where CB is lower, while the
electron occupies the CB orbital at $\Gamma$ but the localized orbital at the off-center $k$-point. Section~\ref{sec:switching} follows what this means for the PES.

\subsection{Displacement-induced dispersion of defect states}
\label{sec:hybridization}

\paragraph{Sampling error derived from two-state model.}
Suppose the defect level always stays below CB as the configuration $Q$
changes, thus do not cross with CB. For the lower state, according to the Hellmann–Feynman theorem \cite{Feynman1939}, the exact derivative with respect to the CB is,

\begin{equation}\label{eq:inherited_dispersion}
\left.
\frac{\partial \varepsilon_-}{\partial \varepsilon_c}
\right|_{\varepsilon_d,V_k}
=
\left\langle \psi_- \left|
\frac{\partial H_k}{\partial \varepsilon_c}
\right| \psi_- \right\rangle
=
1-n_d(k,Q).
\end{equation}
The two limits are simple. For $n_d=0$, the lower state is entirely
CB-like. If $\varepsilon_c$ rises by a small amount,
$\varepsilon_-$ rises by the same amount. For $n_d=1$, the lower
state is fully localized and its energy remains unchanged when 
$\varepsilon_c$ changes. In between, $\varepsilon_-$ rises
with $\varepsilon_c$, but by a fraction set by $1-n_d$.
Thus, for the same CB dispersion and finite coupling, a state that loses localized weight
takes on more of the CB dispersion. In
Fig.~\ref{fig:model_hybridization}(a), the nearly flat curve
at $Q=0$ is close to the localized limit. As $Q$ increases, the
curve takes on more of the CB-like shape, as reflected by the dots.

The dispersion of defect bands arising from the supercell approximation and its influence on BZ sampling have been extensively discussed in previous studies of point defects \cite{Shim2005PRB, Probert2003PRB}. Once the defect band has a substantial dispersion upon lattice displacement, its energy at $\Gamma$ can lie well below its BZ average. To compare
these choices at fixed supercell size, we subtract the full
BZ average from the weighted average over the chosen sampling points $S$,
$\Delta_S(Q)=\langle\varepsilon_-\rangle_S-
\langle\varepsilon_-\rangle_{\mathrm{BZ}}$.
If $1-n_d$ varies little across the sampled energies, we can
approximate it by its value $1-\bar n_d$ at a representative
CB energy. Eq.~(\ref{eq:inherited_dispersion}) then
gives the sampling error of the defect state as a fraction of the
CB sampling error,
\begin{equation}
\Delta_S(Q)\simeq [1-\bar n_d(Q)]
\big[\langle\varepsilon_c\rangle_S-\langle\varepsilon_c\rangle_{\mathrm{BZ}}\big].
\label{eq:sampling_error}
\end{equation}

Fig.~\ref{fig:model_hybridization}(b) shows how the loss of
localized character affects the sampling error. As $Q$ increases
from 0 to 20~amu$^{1/2}$\AA, $n_d(\Gamma)$ decreases from 0.96
to 0.56, and the energy at $\Gamma$ moves farther below the BZ
average. At $Q=20$~amu$^{1/2}$\AA, the $\Gamma$-only result
underestimates the BZ average by about 0.05~eV. The special point
at $k=1/4$ and the equal-weight average over $k=0$ and $1/2$
both give values much closer to the BZ average.

Eq.~(\ref{eq:sampling_error}) describes the sampling error within our two-state model. In DFT, the PES comes from a self-consistent total
energy. To look for the same mechanism there, we first locate
where the total energies from two samplings diverge, then figure out
whether the occupied state loses localized character and gains
dispersion in that region.

\begin{figure}[t]
\centering
\includegraphics[width=\linewidth]{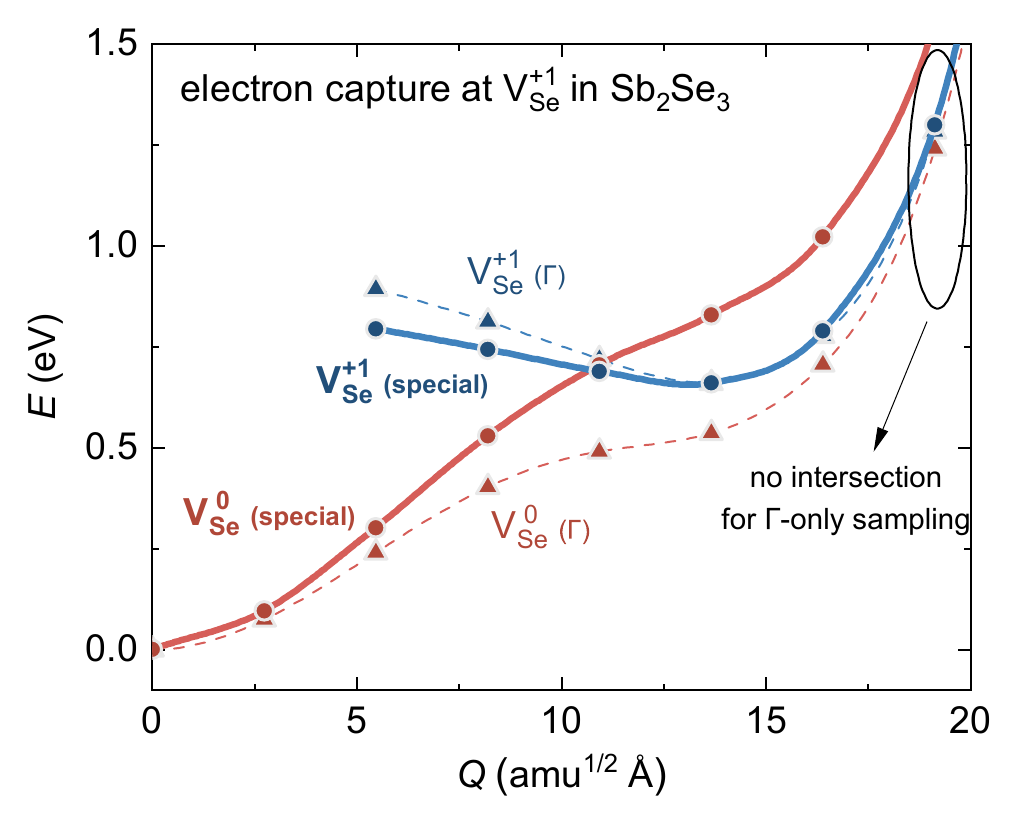}
\caption{
Configuration-coordinate diagram for electron capture by the
selenium vacancy in \sbse{}.
The $\vse^{0}$ and $\vse^{+1}$ PESs are calculated with
$\Gamma$-only sampling (dashed lines) and with the special point
$(1/4,1/4,1/4)$ (solid lines).
}
\label{fig:sbse_cc}
\end{figure}

\begin{figure*}[t]
\centering
\includegraphics[width=0.9\textwidth]{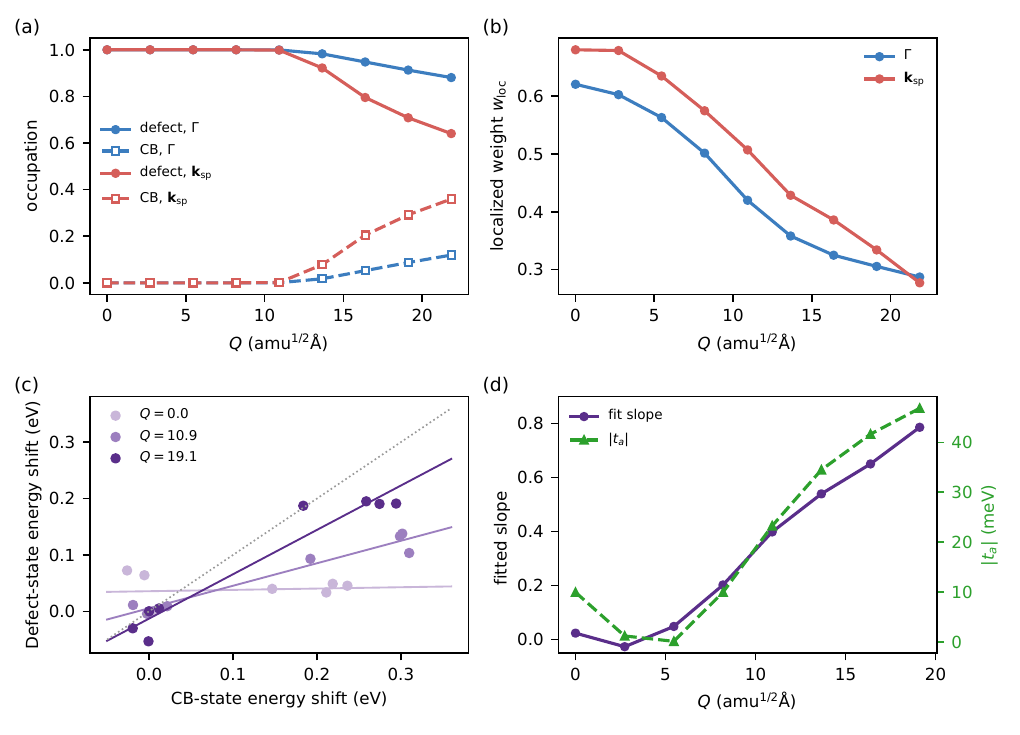}
\caption{
Electronic evolution of $\vse^{0}$ in \sbse{} along the
configuration coordinate.
(a) Kohn--Sham occupations of the defect band (circles) and the
summed occupations of the five lowest conduction bands (squares)
for $\Gamma$-only sampling and for the special point
$(1/4,1/4,1/4)$. Full occupation of one band is normalized to unity.
(b) Site-projected localized weight $w_{\mathrm{loc}}$ of the defect
state.
(c) Defect and CB Kohn--Sham eigenvalues at the
eight points of a $\Gamma$-centered $2\times2\times2$ mesh
(G222), each referenced to its value at $\Gamma$ within the same
self-consistent calculation. Solid lines are linear fits and the
dotted line has unit slope.
(d) Fitted slopes of the Kohn--Sham energy correlations as a
function of $Q$ and effective nearest-image coupling $|t_a|$
estimated along the shortest supercell axis (right axis).
}
\label{fig:sbse_states}
\end{figure*}

\paragraph{Influence of BZ sampling on CC diagram.}
Selenium vacancies have been identified as important defects in Sb$_2$Se$3$, affecting its doping properties and nonradiative carrier recombination \cite{Huang2021Small,Wang2024Joule}.
Electron capture at $\vse^{+1}$ provides a representative example for examining the displacement-induced sampling sensitivity predicted by our two-state model. At the relaxed $\vse^{0}$ geometry ($Q=0$),
% The equilibrium alignment was reported as 1.03 eV in the source manuscript.
the doubly occupied Kohn--Sham defect level lies about 1~eV below
the $\Gamma$-point CBM. Moving toward the relaxed $\vse^{+1}$
geometry brings the defect level closer to CBM. We compare the
two samplings, namely $\Gamma$-only sampling and (1/4, 1/4, 1/4) special $k$-point sampling,  along this same path to locate where the total
energies begin to separate and see whether the difference extends
into the region that determines the carrier capture behavior.

The two samplings give similar PESs near equilibrium
(Fig.~\ref{fig:sbse_cc}). At $Q=8.2$, 10.9, and
13.7~amu$^{1/2}$\AA, the $\Gamma$-only neutral PES lies
0.13, 0.21, and 0.28~eV below the corresponding special $k$-point PES,
respectively. The two charge-state PESs with special $k$-point sampling
intersect near $Q=10.5$~amu$^{1/2}$\AA, with a classical capture
barrier of approximately 0.03~eV. The $\Gamma$-only charge-state
PESs remain separated over the calculated range. Calculations using two additional $2\times2\times2$ $k$-point meshes further confirm the sensitivity of the neutral-state PES to Brillouin-zone sampling (Fig. S1 of the SM). The Monkhorst-Pack $2\times2\times2$ (M222) mesh essentially reproduces the single-special-point result, whereas the $\Gamma$-centered $2\times2\times2$ (G222) mesh yields an intermediate PES. Both the special $k$-point and the G222 mesh cancel the leading contributions from periodic defect images, although higher-order contributions remain (Sec. S4 of the SM). 

The question is therefore what changes in the defect electronic structure around $Q=8$--11~amu$^{1/2}$\AA, where the two samplings already give different energies.

\paragraph{Localization tracking along PES.}
We first check whether differences in occupation could explain
the separation of the neutral PESs. The $\Gamma$-only and
special-point calculations give the same occupations through
$Q=10.9$~amu$^{1/2}$\AA, where the two PESs already differ by
0.21~eV [Fig.~\ref{fig:sbse_states}(a)]. With $\Gamma$-only
sampling, the defect band retains at least 88\% of its full
occupation along the path. At larger $Q$, the conduction bands
become partially occupied, with a larger occupation in the
special-point calculation.
To assess the effect of occupying levels above the
$\Gamma$-point CBM due to dispersion, we apply a band-filling correction
\cite{Lany2008PRB}. The correction vanishes for $Q\leq 10.9$~amu$^{1/2}$\AA, 
and reduces the difference between the
two PESs by up to 0.18~eV at larger displacements
(Supplemental Material, Sec.~S2). Occupation differences
therefore cannot explain the separation near the
intersection of the two charge-state PESs.

We next investigate whether the occupied defect state becomes less
localized as $Q$ increases, which has been predicted by our two-state model. We define $w_{\mathrm{loc}}$ as
the fraction of the total projected weight of the defect
state on 9 neighboring atoms around the defect. Between $Q=0$
and $22$~amu$^{1/2}$\AA, $w_{\mathrm{loc}}$ decreases from
0.62 to 0.29 at $\Gamma$ and from 0.68 to 0.28 at the special
point [Fig.~\ref{fig:sbse_states}(b)]. The decrease in $w_{\mathrm{loc}}$ shows that the defect state
becomes less localized with both $k$-point samplings.
At $\Gamma$, the Kohn--Sham defect level approaches the lowest
CB from below. The energy separation monotonically decreases
from 1.01~eV at $Q=0$ to 0.13~eV at
$Q=19$~amu$^{1/2}$\AA. No level crossing or orbital reordering is observed along
the calculated path. 

Does this less localized state follow the CB dispersion across
the BZ? We plot the defect-state energy against the CB energy
at each of the eight $k$ points in a single $\Gamma$-cented $2\times2\times2$ (G222) calculation
[Fig.~\ref{fig:sbse_states}(c)]. If the two states have similar dispersions, $k$-points with a higher CB energy should also have a higher defect-state energy.
At $Q=0$ the defect-state dispersion is 0.07~eV and is uncorrelated
with that of the conduction band. For $Q\geq8.2$~amu$^{1/2}$\AA,
the dispersion correlation coefficients are 0.91--0.98. The fitted
slope rises from 0.02 at $Q=0$ to 0.20, 0.40, 0.54, and 0.79
at $Q=8.2$, 10.9, 13.7, and 19.1~amu$^{1/2}$\AA, respectively
[Fig.~\ref{fig:sbse_states}(d)]. Together with the decrease in
$w_{\mathrm{loc}}$, this trend is the DFT counterpart of
Fig.~\ref{fig:model_hybridization}(a). The fit shows how
closely the two Kohn--Sham bands track across $k$ points.

In real space, the increased defect-band dispersion is consistent with enhanced wave-function overlap and coupling between the defect and its periodic images \cite{Freysoldt2022PRB}. Along the
shortest supercell axis, the effective coupling
$|t_a|$ (see definition from the SM) estimated from G222 grows from at most 10~meV at
$Q\leq8.2$~amu$^{1/2}$\AA{} to 47~meV at
$Q=19.1$~amu$^{1/2}$\AA{} [Fig.~\ref{fig:sbse_states}(d)]. This trend is similar with the fitted slope, showing the consistency of reason, i.e., displacement causes the delocalization of the defect state, and makes it behave like CB.
The use of special $k$-points to reduce the contributions from periodic-image interactions has been discussed in previous studies \cite{Makov1996PRB,Baldereschi1973PRB,Chadi1973PRB}. In the axial image expansion considered here, both the special $k$-point (1/4, 1/4, 1/4) and G222 cancel the nearest-image terms, whereas the second-image terms enter with opposite signs (see Sec. S4 of the Supplemental Material).

\paragraph{Implications for carrier capture calculations.}
The sampling-induced energy difference between the neutral-state PESs increases as the lattice is displaced toward the equilibrium configuration of the positively charged defect, resulting in a smaller gradient of the neutral-state PES obtained with $\Gamma$-only sampling. For example, between $Q=8.2$ and $10.9$ amu$^{1/2}$ Å, the average slope of the $\Gamma$-only PES is approximately half that obtained with special $k$-point sampling (Table S1 of the SM). Consequently, the two charge-state PESs no longer intersect within the calculated range, as shown in Fig. \ref{fig:sbse_cc}.

To quantify the consequence of this sampling dependence, we calculate the nonradiative electron capture coefficient using the one-dimensional multiphonon approach \cite{Alkauskas2014PRB}. The resulting capture coefficient is $1.2\times10^{-6}$ cm$^3$ s$^{-1}$ for the special $k$ point and $6.8\times10^{-10}$ cm$^3$ s$^{-1}$ for $\Gamma$-only sampling, differing by more than three orders of magnitude. Note that the $\Gamma$-only calculation still yields a finite quantum-mechanical capture coefficient despite the absence of a classical intersection between the two PESs \cite{Shi2015PRB}.

\begin{figure*}[t!]
\centering
\includegraphics[width=0.82\textwidth]{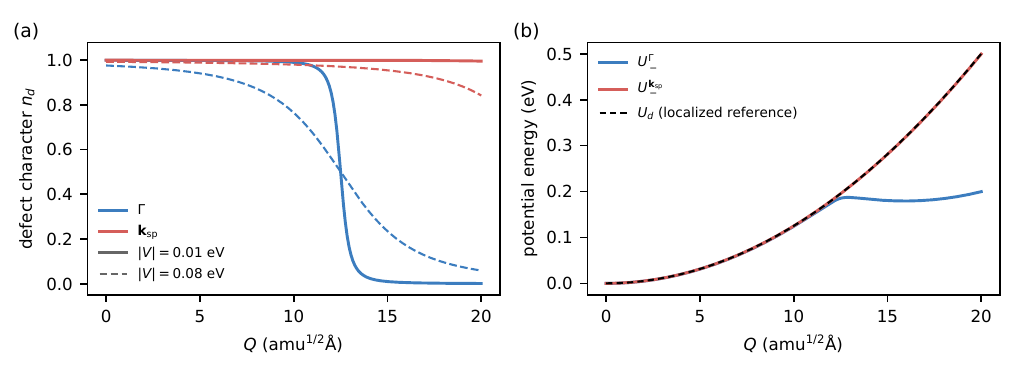}
\caption{
Occupation switching and PES deviation in the two-state model.
The band is $\varepsilon_c(k)=W[1-\cos(2\pi k)]/2$ with
$W=0.90$~eV and $\varepsilon_d(Q)=-0.50+0.04Q$~eV, with $Q$
in amu$^{1/2}$\AA.
(a) Localized weight $n_d$ of the lower state at $\Gamma$ and
$k_{\mathrm{sp}}=1/4$ for $|V|=0.01$~eV (solid) and
$0.08$~eV (dashed).
(b) PESs of the lower state at the two points for $|V|=0.01$~eV
and the localized reference $U_d$, with a common energy zero
$U_d(0)$. The lattice potential is $U_{\mathrm{lat}}=KQ^2/2-gQ$,
where $K=0.0025$~eV/(amu$^{1/2}$\AA)$^2$ and
$g=0.04$~eV/(amu$^{1/2}$\AA).
}
\label{fig:model_switching}
\end{figure*}

These results have important implications for first-principles calculations of defect PESs. When a defect state becomes less localized and inherits the dispersion of the host band upon lattice displacement, preserving its electronic occupation does not eliminate the sampling-induced error in the PES. In such cases, the localization of the defect state, the dispersion of the defect band, and the convergence of the PES with respect to BZ sampling should be examined at each displaced configuration, particularly in the vicinity of the intersection of the two charge-state PESs for carrier capture calculations. When displacement-induced delocalization gives rise to an appreciable defect-band dispersion, sampling at the off-center special $k$-point (1/4, 1/4, 1/4) is expected to reduce the sampling error by canceling the leading contributions from interactions between the defect and its periodic images, but the second-order contribution still exists. Since the contributions from the second-order defect-image interactions have opposite signs for G222 and special $k$-point sampling, the BZ-converged PES is expected to lie between the two results if higher-order contributions are small (see the SM), meanwhile a proper band-filling correction may be needed to avoid any artificial occupation above the $\Gamma$ point CBM.

\FloatBarrier

\subsection{Level-crossing-induced occupation switching}
\label{sec:switching}

\paragraph{Orbital switching at the weak-coupling condition.}
Now we discuss the weak-coupling condition. As we show in the two-state Hamiltonian model in Sec. \ref{sec:tracking_model}, in spite of the displacement-induced delocalization of the defect state at finite coupling, displacement at weak-coupling condition pushes the defect level upward and makes it cross through CB without orbital mixing. At the far-displaced geometry in
Fig.~\ref{fig1}(d), the lowest state at $\Gamma$ is in the
CB (filled blue circle). At the off-center $k$-point,
the localized level may still be the lowest (filled orange circle).
The levels cross directly if $V_{\mathbf{k}}=0$. Weak finite
coupling opens an avoided crossing of $2|V_{\mathbf{k}}|$.

To compare the PESs of these configurations, let
$U_d=U_{\mathrm{lat}}+\varepsilon_d$ be the localized reference
in the model, with a common lattice potential $U_{\mathrm{lat}}$.
If the electron occupies the lower state at $\mathbf{k}$, then
$U_-^{\mathbf{k}}=U_{\mathrm{lat}}+\varepsilon_-$ (Eq. \ref{eq:two_state_eigenvalues}) and,
\begin{equation}
\begin{split}
U_-^{\mathbf{k}}-U_d
&=\tfrac12\left[\delta_{\mathbf{k}}-
\sqrt{\delta_{\mathbf{k}}^2+4|V_{\mathbf{k}}|^2}\right]\\
&\xrightarrow{|V_{\mathbf{k}}|\to0}\min(0,\delta_{\mathbf{k}}).
\end{split}
\label{eq:pes_deviation}
\end{equation}
Eq.~(\ref{eq:pes_deviation}) gives the energy gained with respect to the reference when
the electron is allowed to occupy the lowest state. When the
defect level is lower than CB, the weak-coupling
PES follows the localized reference $U_d$. When the CB
becomes lower, the PES drops below $U_d$ by the separation of the
two levels. Although the total number of electrons remains unchanged, the localized and extended electronic configurations can be associated with different PESs and hence different atomic forces. Such charge-localized PESs can be constructed within the framework of constrained density functional theory \cite{Wu2006}. For a given displaced configuration, a $k$-point mesh can include
points where the electron occupies the defect level, as well as points where
it occupies CB.

In our two-state model system, at $Q=20$~amu$^{1/2}$\AA, the defect level has
already crossed the CB at $\Gamma$
($Q=12.5$~amu$^{1/2}$\AA), but the crossing at the special point
is outside the plot ($Q=23.75$~amu$^{1/2}$\AA) because the
CB energy there is 0.45~eV higher than that at $\Gamma$ (Fig.~\ref{fig:model_switching}). For $|V|=0.01$~eV,
Fig.~\ref{fig:model_switching}(a) shows an almost entirely extended state at $\Gamma$
($n_d=0.0011$) and an almost entirely localized state at the
special point ($n_d=0.9956$). The dashed curves show how a larger
coupling of 0.08~eV makes the change smoother. In Fig.~\ref{fig:model_switching}(b), the
$\Gamma$-calculated PES (blue) flattens after the switch, while 
special-point PES (red) stays close to the reference PES (dashed).

\begin{figure*}[t!]
\centering
\includegraphics[width=0.86\textwidth]{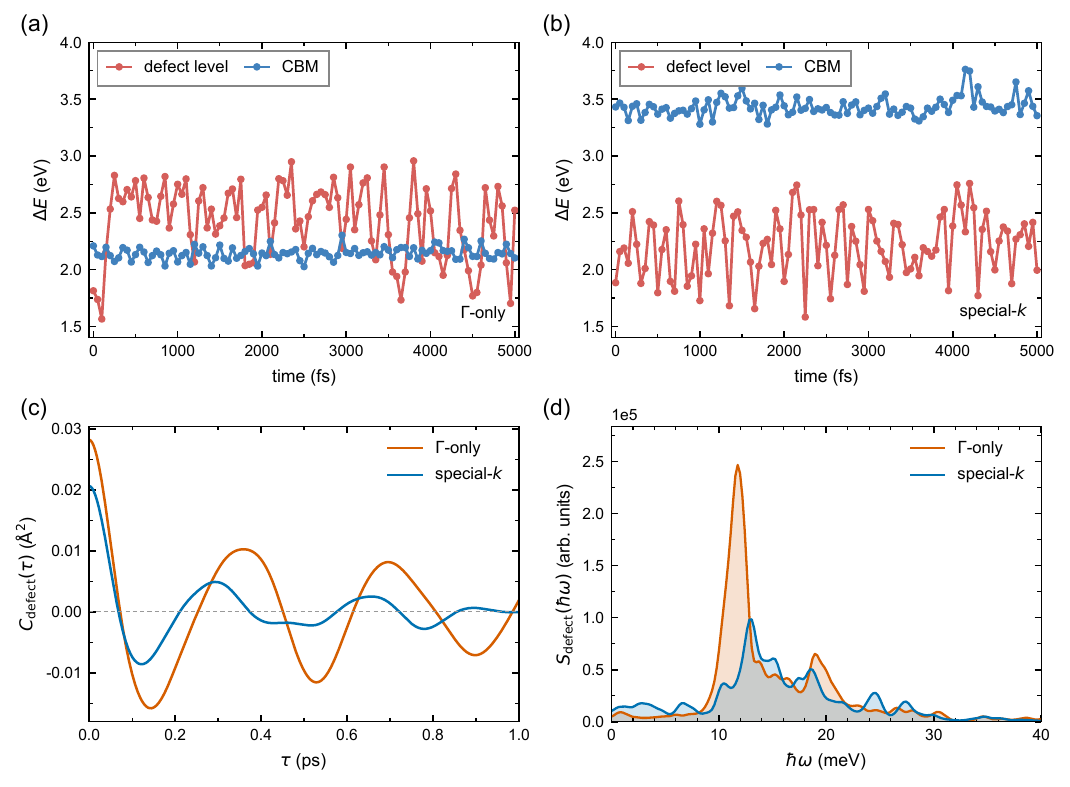}
\caption{
Level alignment and local lattice dynamics of $\vn^{0}$
in GaN at 300~K.
(a),(b) Kohn--Sham defect and lowest conduction energies for
$\Gamma$-only and special-point sampling, referenced to the
corresponding valence-band eigenvalues. The snapshots are
spaced by 50~fs over 5~ps.
(c) Displacement autocorrelation $C_{\mathrm{defect}}(\tau)$
averaged over the four nearest Ga atoms.
(d) Vibrational spectra $S_{\mathrm{defect}}(\omega)$ from
the Fourier transforms in (c).
}
\label{fig:gan}
\end{figure*}

In Born--Oppenheimer MD, a change in the slope of the PES
changes the forces used to advance the atoms. The example below
tests two parts of this picture: whether thermal motion brings
the defect level above the sampled conduction edge, and whether
the trajectories differ in the motion of the atoms around the
defect.

\paragraph{Tracking the occupied state in GaN.}
In wurtzite GaN, the neutral nitrogen vacancy starts with a
localized level close to the $\Gamma$-point CBM.
Early local-density calculations placed the $t_2$-derived
vacancy levels in the conduction band, implying a shallow donor
\cite{Neugebauer1994GaN,VanDeWalle2004JAP}. Hybrid-functional
calculations find a stable neutral vacancy and a
$(+/0)$ charge transition level 0.24~eV below the CBM
\cite{Yan2012APL,Lyons2017npj}. In our 96-atom supercell,
the occupied singlet-derived level at equilibrium is localized
on the four Ga neighbors of the vacancy. Within PBE functional, the level lies
0.21~eV below the $\Gamma$-point CBM and 1.3~eV below the
CB sampled at $(1/4,1/4,1/4)$. A much smaller
shift of the levels can reverse their order at $\Gamma$.

We follow the defect level along two NVT trajectories at
300~K, one sampled at $\Gamma$ and the other at
$(1/4,1/4,1/4)$. The defect level stays
at least 0.7~eV below the CB edge in all 101 snapshots
of the special-point trajectory, with a mean separation of
1.2~eV [Fig.~\ref{fig:gan}(b)]. In the $\Gamma$-only
trajectory it lies above the CBM in 74 of 101 snapshots, with
an average defect--CBM separation of $+0.29$~eV
[Fig.~\ref{fig:gan}(a)]. Whenever the defect level lies above
the CBM in these snapshots, the electron occupies the CB
state and the localized state is unoccupied. The forces in those
frames follow the $\vn^{+}+e^{-}(\mathrm{CB})$ electronic configuration even
though the supercell remains neutral. This is the situation
shown at $\Gamma$ in Fig.~\ref{fig1}(d).

\begin{samepage}
\paragraph{Consequences for the Ga cage.}
We measure the motion of the four Ga atoms on which the
defect state is localized at equilibrium. Their mean-square
displacement about their time-averaged positions is
$C_{\mathrm{defect}}(0)=0.028$~\AA$^2$ for $\Gamma$ and
$0.021$~\AA$^2$ for the special point [Fig.~\ref{fig:gan}(c)].
\end{samepage}

The $\Gamma$-only displacement autocorrelation also oscillates
regularly and decays slowly [Fig.~\ref{fig:gan}(c)]. In the
vibrational spectrum this appears as a narrow peak near 12~meV.
The special-point spectrum is broader and has its strongest
features at higher energies [Fig.~\ref{fig:gan}(d)].
The larger fluctuations and the lower vibration energy are
consistent with a softer Ga cage when the electron occupies
the conduction band.

Unlike the mechanism discussed in Sec. III B, where the sampling dependence arises from the dispersion of the occupied defect state, the problem here originates from a change in the electronic configuration associated with the calculated PES. For donor defects in semiconductors with the CB minimum at $\Gamma$, sampling at an off-center $k$ point can help preserve the localized defect occupation by increasing the energy separation between the defect level and the sampled CB state. However, this does not necessarily guarantee that the localized occupation is preserved at larger lattice displacements. Moreover, increasing the density of the $k$-point mesh does not necessarily resolve this problem, since the defect level may still lie above the CB states at some $k$ points. Therefore, when the PES of a specific localized electronic configuration is of interest, the relative alignment of the defect and CB levels, together with their occupations, should be monitored at displaced configurations. If occupation switching occurs, constrained-occupation or $\Delta$SCF calculations can be employed to follow the target electronic configuration \cite{Kim2019PRB,xiong2025arxiv}.

\section{Conclusions}

In conclusion, we have demonstrated that the reliability of Brillouin-zone sampling in defect calculations depends on the evolution of defect electronic states with lattice displacement. Our $k$-resolved two-state Hamiltonian reveals two mechanisms through which the interaction between localized defect states and extended band states affects the calculated PESs. In the presence of finite coupling, the defect state becomes less localized and inherits the dispersion of the host band, making the calculated PES sensitive to BZ sampling even without changes in electronic occupation. In the weak-coupling regime, the relative alignment of the defect level and the host band at different $k$ points determines whether the electron occupies the localized defect state or an extended band state, resulting in different PESs despite the same nominal defect charge state. These findings indicate that the convergence of total energies at equilibrium and the preservation of defect-state occupations alone are insufficient to ensure reliable PESs away from equilibrium. Instead, the choice of BZ sampling should take into account the evolution of the localization, dispersion, and occupation of defect electronic states along the relevant displacement paths. This is particularly important for first-principles studies of carrier capture, defect migration, and finite-temperature defect dynamics, where the physical properties of interest are governed by the PESs away from equilibrium.

\begin{acknowledgments}
This work was supported by National Key Research and Development Program of China (2024YFB4205002), National Natural Science Foundation of China (12334005, 121881015, 12404089 and 12604123), Science
and Technology Commission of Shanghai Municipality
(24JD1400600).
\end{acknowledgments}

\bibliography{reference_v2}

\end{document}